\documentclass{article}

\usepackage[preprint]{neurips_2026}
\workshoptitle{Sim2Science}

\usepackage[utf8]{inputenc} 
\usepackage[T1]{fontenc}    
\usepackage{hyperref}       
\usepackage{url}            
\usepackage{booktabs} 
\usepackage{amsfonts}  
\usepackage{nicefrac}       
\usepackage{microtype}      
\usepackage{xcolor}         
\usepackage{amsmath}
\usepackage{graphicx}
\usepackage{amsmath}
\usepackage{multirow}
\usepackage{rotating}

\title{Halo Mass Prediction Across Multi-Scale Cosmological Simulations with Domain-Adaptive GNNs}

\author{%
  Abdelrahman Helal\\
  Minerva University\\
  \texttt{abdelrahman@uni.minerva.edu} \\
  \And
 Karla Tame Narvaez\\
  Scientific Computing Division\\ 
  Fermi National Accelerator Laboratory\\ 
  Batavia, IL 60510 \\
  \texttt{karla@fnal.gov}\\
  \And
  Aleksandra \'Ciprijanovi\'c \\
  Scientific Computing Division\\ 
  Fermi National Accelerator Laboratory, Batavia, IL 60510 \\
  Department of Astronomy and Astrophysics\\
  University of Chicago, Chicago, IL 60637\\
  NSF-Simons AI Institute for the Sky (SkAI)\\
  172 E. Chestnut St., Chicago, IL 60611\\
  \texttt{aleksand@fnal.gov}
}

\begin{document}

\maketitle
\begin{abstract}
  Understanding the nature and distribution of dark matter is central to modern cosmology, with increasingly sophisticated simulations providing new opportunities to probe its structure across scales using deep learning. However, differences between them (due to different physical assumptions and code implementations) can lead to domain shift problems, severely limiting generalization of deep learning models. To enable robust learning across simulations and more reliable application to real data in the future, we utilize domain adaptation methods that allow knowledge learned from one simulation to transfer to another. In this work, we focus on domain-adaptation-enabled Graph Neural Networks applied to two simulation suites that differ simultaneously in resolution, simulation volume, and subgrid physics (TNG100 - labeled source domain; FIREbox - unlabeled target domain). We show, for the first time, that even in this more difficult domain shift problem, domain adaptation can improve inference of halo masses across substantially different simulations. We achieve an average error $\epsilon$ reduction by $\sim 50\%$ and an average model improvement of $\Delta R^2=2.033$, crossing from negative to positive predictive performance on the unlabeled target domain.
\end{abstract}
\section{Introduction}
Understanding dark matter (DM) is central to modern cosmology, with studies probing its nature through galaxy rotation curves \cite{Ryden}, gravitational lensing, and particle collisions \cite{cms2024dark}. Advances in cosmological simulations now provide vast datasets that include DM at different scales, enabling machine learning (ML) methods to probe its mass and distribution within and between galaxies. Among these, Graph Neural Networks (GNNs) are particularly promising because they naturally capture the three-dimensional structure of halos and the interactions between them~\cite{villanueva, wu2023learning, garuda}. 
However, ML models trained on one simulation often fail to generalize to another because differences in resolution, volume, and subgrid physics introduce a domain shift. Domain adaptation (DA)~\cite{Wang_2018,wilsongarrett} techniques address this challenge by aligning the source and target domains during training. They have been successfully used with different types of ML models, including GNNs, for a variety of classification and regression tasks in astrophysics and cosmology~\cite{DMII2021,GNN-MMD,Agarwal2024,Parul2024,UDA2023}. 

In the cosmology literature, the attempts to generalize between different simulations were constrained to simulations in the CAMELS suite~\cite{CAMELS}, and they either have different sizes with the same subgrid physics~\cite{garuda} or vice versa~\cite{villanueva}. 
The work by~\cite{villanueva} was among the first attempts to use GNNs to model halos and galaxies. The authors considered different runs from the IllustrisTNG~\cite{TNG2019} and SIMBA~\cite{SIMBA2019} simulations within the CAMELS suite, which have a relatively small box size of $25$ Mpc$/h$. However, their model was trained on one simulation and tested on the other without employing additional DA techniques. The work of~\cite{garuda} extended this approach to larger cosmological volumes, using IllustrisTNG300 ($L_{\rm box}=205$ Mpc$/h$) and TNG-Cluster ($L_{\rm box}=680$ Mpc$/h$), although both simulations share the same underlying subgrid physics. One of the first attempts to explicitly combine DA with GNNs in astrophysics was presented in \cite{GNN-MMD}, where the authors minimized the Maximum Mean Discrepancy (MMD)~\cite{MMD2} while training a GNN to infer the cosmological parameter $\Omega_m$ across the IllustrisTNG and SIMBA simulations. In the context of halo-mass inference, \cite{haloflow} similarly employed MMD, together with an adversarial approach, to improve the transferability of a model that predicts halo mass from galaxy images. 

In this work, we utilize the optimal transport-based SInkhorn Dynamic Domain Adaptation (SIDDA)~\cite{sidda} with the GNN to generalize, for the first time, between IllustrisTNG100 (part of CAMELS) and the high-resolution FIREbox simulation~\citep{firebox}. We choose SIDDA, as in~\cite{sidda} the authors discussed several limitations of MMD-based domain alignment compared to SIDDA, and in their MNIST-M benchmark they demonstrated an improved target-domain accuracy by up to $15\%$ (for $D_4$ model, as shown in their Table 5~\cite{sidda}). We demonstrate that SIDDA significantly improves the robustness of halo-mass predictions across simulations using GNNs. To our knowledge, this is the first application of DA between simulations that differ simultaneously in resolution, simulation volume, and subgrid physics, as well as the first ML application to FIREbox, leveraging its statistical distribution of halos with a spatial resolution only found in zoom-in simulations (See Figure 2 in~\cite{firebox}).

\section{Data}
\label{gen_inst}

\begin{figure}[htb!]
    \centering
    \includegraphics[width=0.75\linewidth]{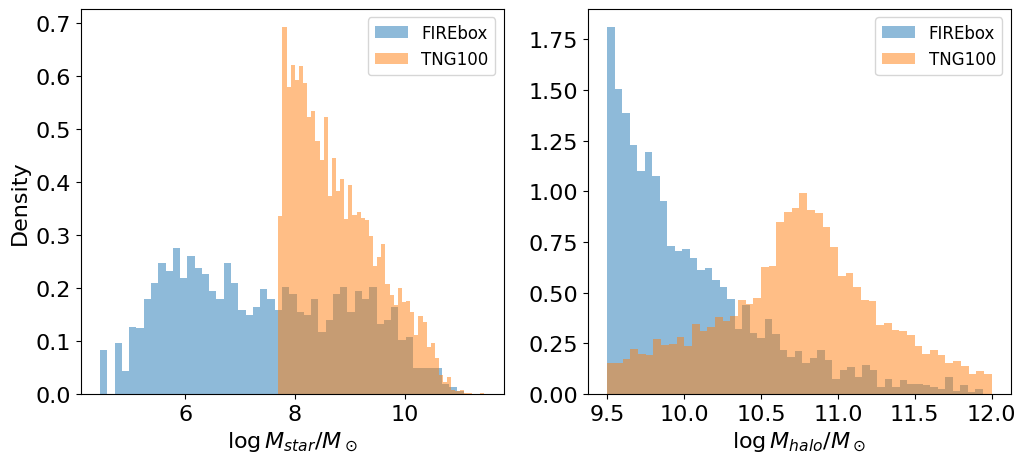}
    \caption{Comparison of the stellar mass distribution (left) and halo mass distribution (right) between TNG100 and FIREbox. The latter resolves halos with stellar masses that are three orders of magnitude lower than TNG100; however, we limit our analysis to halos in the overlapping region. In contrast, the halo mass in TNG100 is much more spread out than FIREbox, which is one of the main challenges for the DA task.}
    \label{fig:mass distribution}
\end{figure}

We use data from the FIREbox simulation and IllustrisTNG100 at redshift $z = 0$. FIREbox uses GIZMO's Meshless Finite-Mass code \cite{gizmo}, while TNG uses AREPO's moving unstructured mesh code \cite{arepo}. In addition to the different subgrid physics models, the simulations differ in the box size (22.1 Mpc vs 75 Mpc), gas softening length (1.5 pc vs 185 pc), mass resolution ($6.26\times 10^4 M_\odot $ vs $1.4 \times 10^6 M_\odot$), and the inclusion of AGN feedback. The wide difference between the two simulations provides a space to test the model's generalization, not only to different simulation codes, but also to different scales, which is a necessary step to apply the models to astronomical observations. From each dataset, we use 
7 GNN node features-- 3D position, 3D velocity, and stellar mass-- with the goal of predicting each of the halo masses i.e., our GNN will be performing a node-level prediction task. We chose to deviate from~\cite{villanueva, garuda} by not including the halo radius to avoid the strong correlation between halo mass and halo radius and because of the inaccessibility of the halo radius information in observational data. 
Due to the difference in mass resolution, FIREbox contains halos with substantially lower stellar masses that do not have corresponding analogs in TNG (Figure \ref{fig:mass distribution}, left). We therefore restrict our analysis to the overlapping stellar-mass range ($7.7\leq\log (M_{\rm star}/M_{\odot})\leq11.08$), ensuring that the model is trained only on regions of parameter space that are represented in both simulations. 
We also apply a halo-mass cut, retaining only halos with $\log(M_{\rm halo}/M_{\odot})>9.5$ to ensure that they are sufficiently massive to support star formation~\cite{massthreshold} (Figure~\ref{fig:mass distribution}, right). Thus, from both simulations we consider only halos within the range $9.5 \leq \log(M_{\rm halo}/M_{\odot})\leq 12$. After these cuts, our final samples contain 1035 halos from FIREbox and 7228 halos from TNG100. We then split each sample into training, validation, and test sets using a 80\% : 10\% : 10\% ratio. The resulting datasets are publicly available on our Zenodo repository.

\section{Methods}

To capture the physical connections between halos, we construct a radius graph, where 
node $i$ is connected to all nodes within radius $r$. We find $r=1$ in the standardized distances to achieve the highest performance. Following the design of \cite{garuda}, we build the GNN with 2 message passing layers using the GraphSAGE algorithm \cite{graphsage} with 64 hidden nodes. The message passing is followed by a 2-layer perceptron with 128 hidden channels that performs a likelihood-free inference to output the mean and standard deviation of the log halo mass. To do so, we use the loss function as in~\cite{villanueva}:

\begin{equation}\label{plain loss}
    \mathcal{L}_{\hat{y}, \sigma} = \log (\sum_{i\in n} (y_i- \hat{y_i})^2) + \log  (\sum_{i \in n} ((y_i-\hat{y_i})^2 - \sigma_i^2)^2), 
\end{equation}
where $y_i$ and $\hat{y_i}$ are the true and predicted halo mass, respectively, $\sigma_i$ is the standard deviation for halo $i$, and $n$ is the batch size\footnote{Since our datasets are relatively small, we run the forward pass on the full dataset, but for larger datasets, the same loss function can be applied per batch.}. We first train the model on one simulation using the task loss $\mathcal{L}_{\hat{y},\sigma}$ and directly evaluate it on the other without DA (No-DA run). Intrinsic differences between the simulations, including shifts in feature and target distributions, limit generalization. To address this domain shift, we employ SIDDA~\cite{sidda}, which minimizes the Sinkhorn divergence~\cite{sinkhorn} between the source and target latent distributions to align their representations.
Following~\cite{sidda}, the total objective combines the main task loss with the Sinkhorn domain-alignment loss through two learnable weighting parameters, $\eta_1$ and $\eta_2$, which are jointly optimized with the model parameters during training:
\[
\mathcal{L} = \frac{1}{2\eta_1^2}\mathcal{L}_{\hat{y}, \sigma}
+ \frac{1}{2\eta_2^2}\mathcal{L}_{DA}
+ \log\big(|\eta_1||\eta_2|\big),
\]
 
where $\mathcal{L}_\text{DA} = S_b(z^s, z^t)$ is the entropic Sinkhorn divergence
between source $z^s$ and target $z^t$ latent features. The strength of the entropic
regularization is controlled by a blur parameter $b$,
which is recomputed dynamically in each batch from the pairwise distances between
layer-normalized source and target features, as in the SIDDA paper.

Unlike the original SIDDA implementation, we additionally use the Kantorovich dual potentials $(F, G)$ returned by the Sinkhorn solve computed with the \texttt{geomloss} package~\cite{GeomLoss2019}, which decompose the transport cost as
$S_b \approx \tfrac{1}{n}\sum_{i=1}^n F_i + \tfrac{1}{m}\sum_{j=1}^m G_j$,
with $F_i$ and $G_j$ the individual transport cost of the $i$-th source point
(source batch of size $n$) and $j$-th target point (target batch of size $m$), respectively.
We convert the source potentials $F_i$ into softmax weights
$w_i = \mathrm{softmax}_i(-F_i/\tau)$ and use them to re-weight the main task loss
per source sample,
$\mathcal{L}_{\hat{y}, \sigma}  = \sum_{i=1}^n w_i\,\mathcal{L}_{\hat{y}, \sigma} (f(z^s_i), y_i)$,
upweighting source examples that are already cheap to transport to the target
distribution and downweighting more distant ones. The temperature $\tau$ controls
the sharpness of the reweighting, and we use $\tau=1$ (moderate
reweighting where all samples can contribute)~\footnote{When $\tau\rightarrow0$, weighting uses hard
selection of only the most-aligned samples, and when $\tau\rightarrow\infty$ weighting is uniform and equivalent to standard SIDDA.}.
We also test reweighting the discrete measures (source and target latent distributions we are trying to match) fed into the Sinkhorn solve itself,
via an exponential moving average (EMA) of the source weights. The EMA weights
$w_{t-1}$ from the previous batch are used as the source measure for the current
batch's Sinkhorn solve; the resulting potentials $F_t$ are then used to update the
EMA for the next batch,
$w_t = \alpha_\text{ema}\, w_{t-1} + (1-\alpha_\text{ema})\,\mathrm{softmax}(-F_t/\tau)$,
focusing the transport plan on the overlapping support of the two distributions
rather than forcing full-distribution alignment. We use an EMA momentum
coefficient $\alpha_\text{ema}=0.9$ for smooth, stable weight updates.

\section{Experiments and Results}

The code used to obtain the results can be found on our GitHub page~\footnote{\url{https://github.com/abdelrahman-helal/DA_FIREbox_TNG.git}}. We compare four settings: (1) a source-only baseline with no domain-alignment loss (i.e., No-DA run); (2) a standard SIDDA run with uniform (unweighted) Sinkhorn alignment; (3) a reweighted variant that uses the Kantorovich potentials to weight discrete measures that define the next OT problem; (4) to weight the per-sample main task loss. We consider TNG100 as our labeled source domain and FIREbox as our unlabeled target domain data. 
To run all experiments, we used a local GeForce RTX 3050 Ti GPU, and the training time for the 4 model variants combined was around 6 minutes. We use Adam optimizer~\cite{AdamAM} with a learning rate of $0.005$ and run it for 200 epochs, including 10 warm-up epochs. 
We compare the model performance using three metrics: the coefficient of determination $R^2$, the mean relative error $\epsilon$, and the $\chi^2$, defined as: 
\begin{equation}
\quad
R^2 = 1 - \frac{\sum_{i=1}^{N}(y_{i} - \hat{y}_i)^2}{\sum_{i=1}^{N}(y_{i} - \overline{y})^2}, \quad \epsilon = \frac{1}{N}\sum_{i=1}^{N} \frac{|y_i - \hat{y}_i|}{y_{i}}, \quad
\chi^2 = \frac{1}{N}\sum_{i=1}^{N} \frac{(y_i - \hat{y}_i)^2}{\sigma_i^2},
\end{equation}
where $\overline{y}$ is the mean log halo mass. $\chi^2$ measures how well the model predicts the standard deviation: a value near 1 indicates good agreement, while higher (lower) values indicate underestimated (overestimated) uncertainty. We retrain our models for 20 different random seed initializations, and report results on source and target test data in Table \ref{tab:da-variants}. The top four rows show the performance of one of our models with a fixed random seed (Seed 2), while the bottom four rows show the mean performance across all random seeds. Across all experiments, SIDDA substantially improves target-domain performance compared with No-DA. Adding either regression or OT reweighting provides further gains, with a mean improvement in $\epsilon$ of $48\%$, and up to $\Delta R^2=2.033$ across 20 seeds, including cases where $R^2$ shifts from negative to positive. DA also slightly improves mean source-domain $R^2$, while mean $\epsilon$ remains comparable to or slightly below the No-DA case. This source-domain improvement has also been observed previous DAstudies~\cite{DMII2021,UDA2023}.  In our case, combining both reweighting schemes provides no additional benefit.

\begin{table}[t!]
\caption{Comparison of model performance when trained without and with three DA variants on source (Src) and target (Tgt) test sets; Seed 2 model - top four rows, mean performance ($\pm$ standard deviation) over 20 seeds - bottom four rows.}
\label{tab:da-variants}
\centering
\resizebox{\textwidth}{!}{
\begin{tabular}{c|l|cccccc}
\toprule
  & Variant & Src $R^2$ & Tgt $R^2$ & Src $\epsilon$ & Tgt $\epsilon$ & Src $\chi^2$ & Tgt $\chi^2$ \\
\midrule
  \multirow{4}{*}{\rotatebox{90}{Seed 2}}
  & No-DA                 & \textbf{0.478} & $-2.113$ & \textbf{0.027} & 0.074 & 0.715 & 3.384 \\
  & SIDDA                 & 0.442 & 0.292    & 0.032 & 0.033 & \textbf{0.920} & \textbf{1.016} \\
  & SIDDA + OT-reweight  & 0.372 & \textbf{0.426} & 0.034 & \textbf{0.029} & 1.469 & 1.165 \\
  & SIDDA + Loss-reweight & 0.458 & 0.251 & 0.031 & 0.034 & 0.635 & 0.758 \\
\midrule
  \multirow{4}{*}{\rotatebox{90}{Mean}}
  & No-DA                 & 0.394$\pm$0.116 & $-1.742\pm0.816$ & 0.031$\pm$0.003 & 0.069$\pm$0.012 & 1.508$\pm$1.210 & 15.606$\pm$32.937 \\
  & SIDDA                 & 0.398$\pm$0.074 & 0.194$\pm$0.264 & 0.032$\pm$0.003 & 0.035$\pm$0.006 & 1.193$\pm$0.525 & 1.383$\pm$0.918 \\
  & SIDDA + OT-reweight  & 0.398$\pm$0.079 & 0.262$\pm$0.177 & 0.033$\pm$0.003 & 0.033$\pm$0.005 & 1.067$\pm$0.338 & 1.088$\pm$0.266 \\
  & SIDDA + Loss-reweight & $\textbf{0.398}\pm$0.065 & \textbf{0.291}$\pm$0.099 & \textbf{0.031}$\pm$0.002 & \textbf{0.033}$\pm$0.003 & \textbf{1.053}$\pm$0.268 & \textbf{1.057}$\pm$0.325 \\
\bottomrule
\end{tabular}
}
\end{table}

\begin{figure}[th!]
    \centering
    \includegraphics[width=1\linewidth]{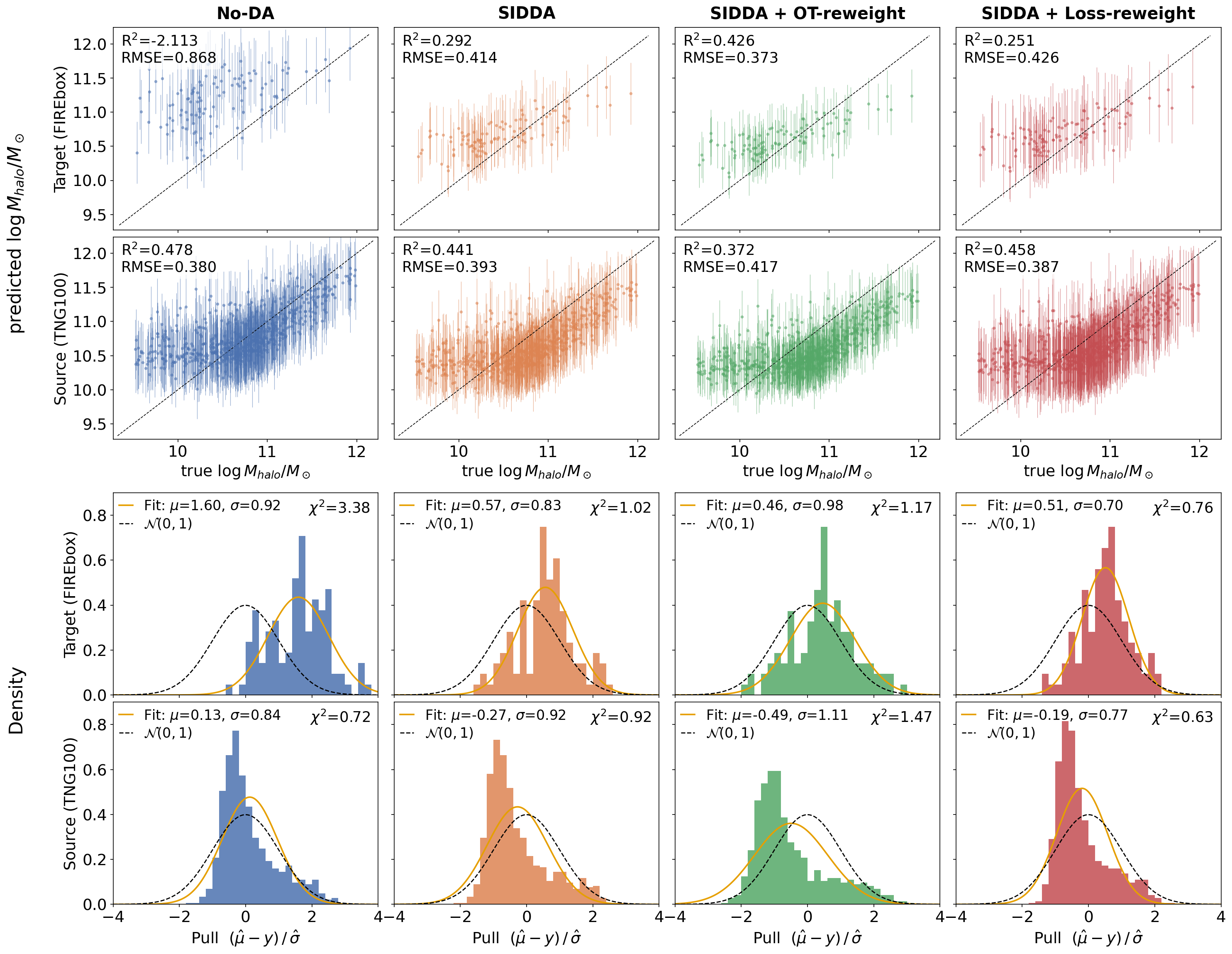}
    \caption{Comparison of models trained without DA (No-DA, blue), with SIDDA (orange), and with additional OT (green), or task-loss reweighting (red). All models are trained on TNG100 as the source domain and evaluated on FIREbox as the target domain. The first and third rows show target-domain predictions and pulls, while the second and fourth rows show the corresponding source-domain results. All models perform well on the source domain, but the No-DA model generalizes poorly to FIREbox. SIDDA substantially improves target-domain performance, with further gains from the additional reweighting schemes.}
    \label{fig:tng100-fire}
\end{figure}

Figure~\ref{fig:tng100-fire} (top two rows) shows predicted means and standard deviations for a fixed random seed model (Seed 2) trained without DA (No-DA, blue) and with SIDDA (orange), OT reweighting (green), or task-loss reweighting (red), evaluated on source and target test sets. DA improves target-domain predictions, improving alignment with the diagonal (true = predicted). We further assess uncertainty calibration using the pull distribution, which should follow $N(0,1)$ for a well-calibrated model. Per-sample pull is calculated as $\textit{Pull}_i=(\hat{y}_i-y_i)/\sigma_i$. If the standard deviation of the pull distribution is close to 1, the predicted errors $\sigma_i$ are correctly scaled. If the mean of the pull distribution is away from zero, this indicates a systematic bias in $\hat{y}_i$ independent of $\sigma_i$'s scale. As shown in the bottom two rows of Figure~\ref{fig:tng100-fire}, all four panels exhibit near-unity pull widths, indicating reasonably well-scaled $\sigma_i$ across methods; SIDDA and its reweighting variants instead reduce the pull mean from 1.60 (No-DA) to $\sim0.5$, reflecting a decrease in systematic bias rather than a change in uncertainty scale. 

We find that models trained on TNG100 generalize better to FIREbox than those trained in the reverse direction, and therefore do not present the latter results explicitly. This asymmetry is consistent with~\cite{villanueva}, who also found better transfer from IllustrisTNG to SIMBA, which, like FIREbox, uses the GIZMO code. While they attributed this behavior partly to the large-scale AGN feedback implemented in SIMBA, this explanation does not apply to our case because FIREbox does not include AGN feedback. Our models trained on FIREbox achieve better source-domain performance and smaller predicted uncertainties $\sigma_i$; however, their pull widths remain broader than 1, indicating that these smaller $\sigma_i$ are underestimated rather than genuinely tighter. This may be related to FIREbox's narrower halo-mass distribution and smaller sample size, which facilitate learning (and a false sense of precision) within the source domain but limit generalization to the broader TNG100 distribution, even with DA.

\section{Conclusion}

In this work, we apply an automated DA method based on SIDDA to improve the robustness of GNNs for halo-mass predictions across TNG100 and FIREbox simulations. To our knowledge, this is the first application of GNNs to the FIREbox simulation, and the first DA application that aims to build robust models that can bridge the gap between simulations that differ simultaneously in resolution, simulation volume, and subgrid physics. We show that, when trained with DA on TNG100 as the source domain and FIREbox as the target domain, it is possible, on average, to reduce the mean relative error $\epsilon$ by $\sim 50\%$ on the target dataset. 

In Table \ref{tab:da-variants}, we show the mean and standard deviation for each metric across 20 seeds, and while the SIDDA variants are consistently better than no-DA, the former's performance metrics ranges still overlap, with no significant advantage for one approach over the other. Although aggregating more data from FIREbox might improve the variability in the target predictions, the model is expected to be more certain on the source, given that it has seen its labels during training. We also note that source-domain predictions (with and without DA) yield $R^2 < 0.5$, indicating that the base model could benefit from more improvements through feature engineering or changes to the GNN architecture (e.g., layer count and size). While \cite{garuda, haloflow} achieve better results on TNG, our focus was on improving target-domain predictions, which improved substantially and could be further enhanced by refining the base model.

\begin{ack}
The authors thank Robert Feldmann and the FIRE collaboration for providing access to the FIREbox data. AH is thankful to Ben Richard and Raquel Ribeiro for their mentorship and feedback during the first stage of the project.\\
\textit{Funding:} This work was produced by Fermi Forward Discovery Group, LLC under Contract No. 89243024CSC000002 with the U.S. Department of Energy, Office of Science, Office of High Energy Physics. Publisher acknowledges the U.S. Government license to provide public access under the DOE Public Access Plan DOE Public Access Plan
(\url{http://energy.gov/downloads/doe-public-access-plan}). The work of A.\'C. and K.T.N. was supported by the DOE Grant DE-SCL0000156.\\
\end{ack}

\bibliographystyle{abbrv}
\bibliography{ref}


\appendix

\end{document}